\documentclass[mlabstract,onecolumn]{jmlr}

\usepackage{booktabs}
\usepackage{longtable}

\jmlrvolume{}
\firstpageno{1}
\jmlryear{2026}
\jmlrworkshop{Symmetry and Geometry in Neural Representations}

\jmlrproceedings{NeurReps}{Extended Abstract Track}

\title[In Silico Visual Property Representations]
{In Silico Analysis of Visual Property Representations\titlebreak Across Cortical Regions and Representational Metrics}

\author{%
  \Name{Navve Wasserman}\\
  \addr Weizmann Institute of Science
  \AND
  \Name{Colin Conwell}\\
  \addr After Thought \& MIT CSAIL
}

\begin{document}
\maketitle

\vspace{-0.3cm}
\begin{abstract}

Visual neuroscience often faces a tradeoff between experimental control and stimulus richness: tightly controlled studies typically probe a small number of properties, whereas natural-image datasets provide scale and realism, but contain many entangled sources of variation. We introduce an \emph{in silico} framework that combines generative image editing with image-to-fMRI models to study controlled variation in naturalistic face images. We vary one facial property at a time within matched image sets and repeat the same edits across diverse identities. The predicted responses show broad but heterogeneous property representation across visual cortical regions. We assess the consistency of these patterns across three image-to-fMRI models and nine participants from two fMRI datasets. We further compare five complementary analysis families (response sensitivity, cross-identity representational geometry, coding-direction consistency, linear decoding, and property-wise encoding) and find that they agree only partially. Together, the framework enables controlled comparisons across diverse, naturalistic images and visual cortical regions, and the results suggest that conclusions about what is “represented” depend on the question we ask and the metric we use to answer it.

\end{abstract}



\section{Introduction}
\label{sec:introduction}

A central goal of visual neuroscience is to determine which properties of a visual stimulus are represented across cortex and how those representations are organized. Classical experiments achieve strong experimental control by varying a small number of carefully selected stimulus dimensions, but consequently probe only a limited property space. Conversely, large natural-image datasets provide scale and ecological richness \citep{Allen2022NSD,Gong2023NOD}, but many visual factors vary simultaneously and are therefore difficult to disentangle. A major challenge is thus to combine the \emph{control} of designed experiments with the \emph{scale and richness} of naturalistic stimulus sampling.

\begin{figure}[t]
  \centering
  \includegraphics[width=0.98\textwidth]{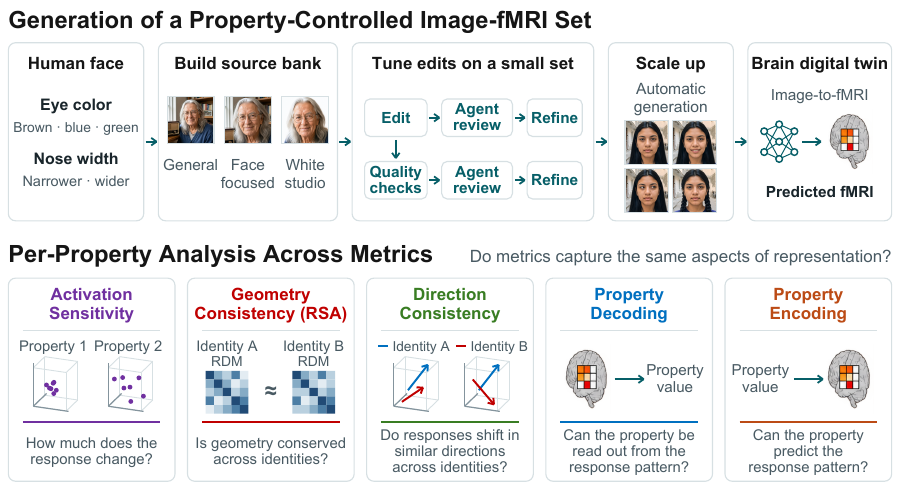}
  \vspace{-0.5cm}
  \caption{\textbf{Controlled facial edits and measures of representation.}
  We build a source bank in three image presentations, refine facial edits through agent review and quality checks, and generate matched variants at scale. Image-to-fMRI models fitted to measured fMRI predict responses to the edited images. The lower panel illustrates five ways to assess property representation in these responses.}
  \label{fig:overview}
  \vspace{-0.6cm}
\end{figure}

Recent advances in neural encoding models (``digital twins'') and generative models make it possible to explore substantially larger stimulus spaces \emph{in silico} \citep{Gu2021NeuroGen,Gifford2025RNC,Wasserman2025BrainExplore,Hwang2025InSilico,Rong2025Neural,Golbari2026BrainTRACE}. These approaches expand the range of hypotheses we can explore computationally and help prioritize them for targeted fMRI experiments in vivo. Here, we introduce a framework for generating matched sets of naturalistic face images that target one facial property at a time across diverse identities (Fig.~\ref{fig:overview}). We use three image-to-fMRI models to predict responses to these edits for nine participants from the Natural Scenes Dataset (NSD) \citep{Allen2022NSD} and LAION-fMRI \citep{Zerbe2026LAIONfMRI}.

This framework allows us to ask what it means for a property to be ``represented''. Response sensitivity measures how much the response changes, and linear decoding asks whether the property can be recovered from the response \citep{Kamitani2005Decoding,Haynes2005Orientation}. We use representational similarity analysis (RSA) and coding-direction consistency to assess whether response structure is shared across identities \citep{Kriegeskorte2008RSA,Bernardi2020Geometry}. We compare the measures applicable to each property across eight visual regions, including the occipital face area (OFA) and two fusiform face areas (FFA-1 and FFA-2).

\vspace{-0.3cm}
\section{Framework}
\label{sec:framework}
\vspace{-0.1cm}

Our framework combines controlled generation of naturalistic face images with image-to-fMRI models to study how facial properties are represented across visual cortex (Fig.~\ref{fig:overview}). We start with three source-image presentations (general scenes, face-focused views in context, and white-studio portraits) and edit one property at a time within each source image. An automated pipeline uses agent review and quality checks to refine the edit instructions on a small set before applying them across identities. We then predict responses to the edited images for nine participants, four from NSD and five from LAION-fMRI, using DINOv2 and CLIP variants of the Universal Brain Encoder \citep{Beliy2024UBE} and the Adeli transformer \citep{Adeli2023Transformers}. Within each visual region, we quantify response sensitivity, cross-identity representational geometry, and coding-direction consistency, and evaluate linear decoding and property-wise encoding. Appendices~\ref{sec:stimulus_generation}--\ref{sec:evaluation_validation} detail the procedures. 

\begin{figure}[ht]
  \centering
  \includegraphics[width=\textwidth]{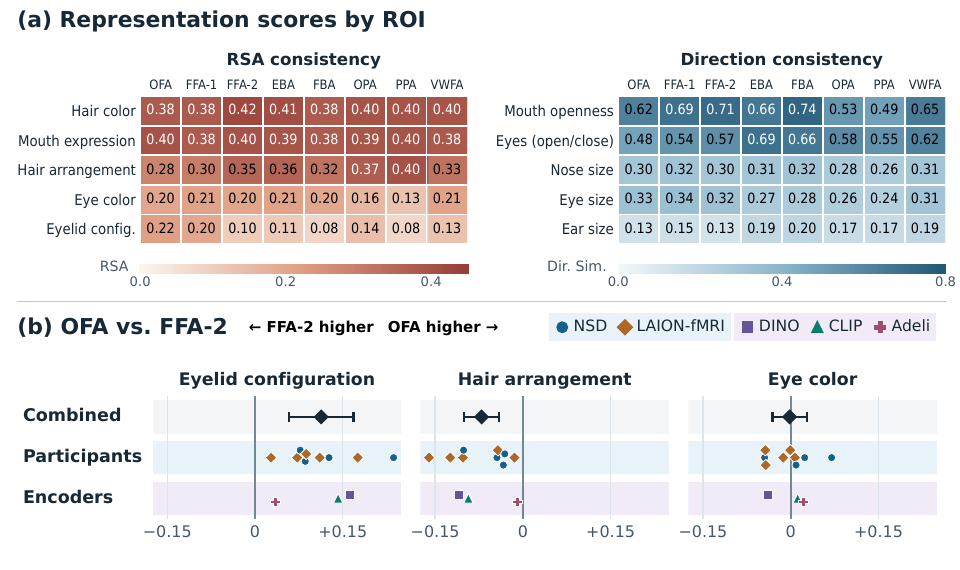}
  \vspace{-1.2cm}
  \caption{\textbf{Representation of controlled facial properties across cortical regions.}
  \textbf{(a)} Adjusted cross-identity RSA for selected categorical edits and direction consistency for selected ordered and binary contrasts across eight ROIs.
  \textbf{(b)} Paired adjusted RSA differences (OFA minus FFA-2) on matched held-out identities. Diamonds show combined estimates with simultaneous 95\% source-identity bootstrap intervals. Participant points average across encoders, and encoder points average across participants. Full results are in Figs.~\ref{fig:supp_atlas} and~\ref{fig:supp_pairs}.}
  \label{fig:main_maps}
  \vspace{-0.6cm}
\end{figure}

\section{Results}
\label{sec:results}

\paragraph{Controlled properties show distinct regional profiles.}
By varying one facial property at a time within matched image sets, we could examine how each edit shaped the predicted fMRI responses across regions. The resulting profiles revealed broad similarities and finer regional differences (Fig.~\ref{fig:main_maps}a). For eyelid configuration, OFA and FFA-1 showed more consistent response geometry across faces than the place- and word-selective ROIs. For mouth expression, OFA and both fusiform face regions showed similar adjusted RSA. Overall, related ROIs showed evidence of representation for many of the same properties, with finer differences in which properties scored highest on each measure (Fig.~\ref{fig:supp_atlas}).

\paragraph{Direct comparisons between ROIs.}
Evaluating regions on the same edited images lets us compare areas with distinct visual functions and identify finer differences among related areas. We assessed the consistency of these differences using predictions from three image-to-fMRI encoders for nine participants from NSD and LAION-fMRI. Figure~\ref{fig:main_maps}b compares OFA and FFA-2 for three properties. Alongside the combined estimate, it shows each participant's estimate averaged across encoders and each encoder's estimate averaged across participants. The two regions had similar adjusted RSA scores for eye color, with a near-zero combined difference and a direction that varied across participants. For eyelid configuration, adjusted RSA was higher in OFA than in FFA-2. Hair arrangement showed the reverse pattern. Both orderings held in every participant and encoder summary, and the simultaneous intervals for both contrasts excluded zero (more comparisons in Fig.~\ref{fig:supp_pairs}).

\begin{figure}[!t]
  \centering
  \includegraphics[width=\textwidth]{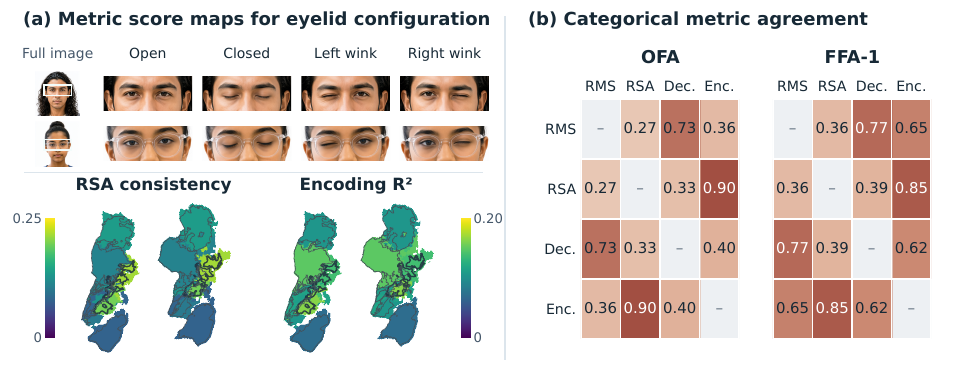}
  \vspace{-1.1cm}
  \caption{\textbf{Facial property representation depends on the metric.}
  \textbf{(a)} The image strips illustrate the four eyelid conditions for two example identities. The cortical maps display ROI-level adjusted RSA and encoding $R^2$ for eligible held-out identities across three image presentations, three encoders, and nine participants. Across eight ROIs, the observed peaks are in OFA for RSA and FFA-1 for encoding.
  \textbf{(b)} Metric agreement across seven categorical facial properties in OFA and FFA-1. Each cell shows the median of nine within-participant Pearson correlations.}
  \vspace{-0.5cm}
  \label{fig:metric_correlations_face}
\end{figure}

\paragraph{Representational metrics capture distinct aspects of visual-property coding.}
Figure~\ref{fig:metric_correlations_face}a shows cortical maps of adjusted RSA and encoding $R^2$ for eyelid configuration, alongside examples from our dataset. We zoom in on the edited area for display and use the full images to predict fMRI responses. The two maps highlight different regions for the same property, showing how its regional profile depends on which metric we use.
Figure~\ref{fig:metric_correlations_face}b asks whether a property that scores highly on one measure also scores highly on another within the same ROI.
In OFA, for example, RSA tracked encoding much more closely than decoding (median within-participant $r=.90$ and $.33$, respectively). The pattern of agreement also varied by region. Decoding and encoding tracked each other more closely in FFA-1 than in OFA. Which properties appear most strongly represented therefore depends on the measure, and how much that choice matters can vary across ROIs (Fig.~\ref{fig:supp_metric_atlas}).

\paragraph{Discussion.}
The large-scale analysis reveals systematic differences not only in \emph{where} visual properties are represented, but also in \emph{how} they are represented.  Because the present responses are predicted by an image-to-fMRI model, we view the framework as a way to perform large-scale controlled analyses that can generate and prioritize hypotheses for future in-vivo fMRI experiments. More generally, the different metrics capture distinct and only partially overlapping aspects of neural representation, emphasizing that conclusions about what is ``represented'' depend on how representation is defined and measured.

\paragraph{Acknowledgments.}
We gratefully acknowledge the support of the Brains, Minds, and Machines Summer School in the initial development of this project, as well as After Thought for further funding and material support.

\bibliography{references}

\clearpage
\appendix

\setcounter{figure}{0}
\renewcommand{\thefigure}{S\arabic{figure}}
\renewcommand{\theHfigure}{supplement.\arabic{figure}}

\makeatletter
\newcommand{\appendixfigurecaption}[1]{\def\@captype{figure}\caption{#1}}
\makeatother

\newcommand{\suppcontinued}[2]{%
  \par\smallskip\small\textbf{Figure~\ref{#1} (continued).} #2\par
}

\begin{center}
{\LARGE\bfseries Appendix}
\end{center}

\section{Property-Controlled Face Stimulus Generation}
\label{sec:stimulus_generation}

Each stimulus set starts from a synthetic source portrait. We use that portrait both as a view of the face in context and as the reference for two closer views. Together, these parent images form a reusable source bank for property edits. As shown in Figure~\ref{fig:overview}, we first developed editing and verification methods on small image sets, then applied the finalized methods automatically to generate the training bank and the held-out test bank. Figure~\ref{fig:supp_stimuli} shows complete example sets.

\subsection{Source prompts and image presentations}

\paragraph{Source prompt authoring.} For each source prompt, we chose five compatible property states, drawing from categorical states and named levels of ordered properties. GPT-6.1 Sol \citep{OpenAI2026GPT61Sol}, the lead agent, incorporated those states into a complete description of a photograph, including the person's appearance, clothing or accessories, surroundings, camera framing, and lighting. The descriptions varied both the way features occurred together and the broader photographic context. We stored the full prompt and generation seed with the source identity. The specified states guided coverage across the bank. Eligibility for subsequent edits depended on the generated image and the feature being edited.

\paragraph{General contextual portraits.} We generated each original independently from its text prompt using FLUX.2-klein-9B \citep{BlackForestLabs2026FluxKlein} at $1024\times1024$ pixels, with four denoising steps and guidance 1.0. These portraits include the surrounding scene and typically the shoulders or upper body, while keeping enough facial detail for property edits.

\paragraph{Face-focused contextual portraits.} We passed the general portrait to Qwen-Image-2.1 \citep{Qwen2026Image21} and prompted it to reframe the same person in the same location. The framing instructions kept the crown, hairstyle, and chin in frame, aimed for the head and hair to occupy about 80--85\% of the image height, and limited the visible torso to a collar or small part of the shoulders. The result places more of the image area on the face while retaining the original setting.

\paragraph{White-background portraits.} Qwen-Image-2.1 also produced whole-head close-ups against a plain white studio background. One route made the white portrait directly from the general image. A second route first adjusted the head toward a frontal view and then used that intermediate to construct the white portrait. White and contextual close-ups can therefore differ in head orientation and framing as well as background. The derivation records link both routes to the original source identity. The recorded view-construction settings used native $1024\times1024$ images and 20 denoising steps.

\subsection{Development and automated generation}

\paragraph{Method development.} On small development sets, GPT-6.1 Sol compared candidate edits with their parent images to judge whether the intended change was visible and whether identity and unrelated content were preserved. The agent used these comparisons to refine edit prompts and select an editing method, including image model editing or local geometric warps where applicable. It also compared the automated verification outputs with its visual assessments to refine verifier prompts and choose which vision-language model or numerical geometry check to use. This process yielded an editing and verification procedure for each property and image presentation.

\paragraph{Automated generation.} We froze the selected editing methods, instructions, and verification procedures before applying them to both stimulus banks. Qwen-Image-2.1 generated the categorical edits, ordinal mouth-openness edits, and nose-width edits. Ear, eye, and nose size used deterministic local image warps guided by MediaPipe Face Landmarker \citep{GoogleAIEdge2026FaceLandmarker} and a BiSeNet face parser with a ResNet-18 backbone \citep{Yu2018BiSeNet,Valikhujaev2024FaceParsing}. We reused eligible parent images across properties and generated each condition in a matched set independently from the same parent. For example, a single parent supplies the loose, ponytail, bun, one-braid, and two-braid hair conditions. Source-relative tasks use the unchanged parent as the reference between the two edited conditions. For nose width, for example, these are narrower, original, and wider.

\subsection{Image verification and selection}

\paragraph{Source scores.} \emph{Source naturalness} (SN) rates the photographic plausibility of the source, including its anatomy and lighting. \emph{Source artifact absence} (SA) assesses whether the source is free of visible generation defects such as duplicated anatomy or broken contours. We reuse these two scores across properties when the parent image and verification procedure are the same. \emph{Property editability} (E) assesses whether the relevant feature is sufficiently visible and suitable for editing in that source, regardless of the specific condition requested.

\paragraph{Edit scores.} \emph{Target naturalness} (TN) and \emph{target artifact absence} (TA) apply the photographic plausibility and artifact criteria to the edited image. \emph{Target alignment} (AL) checks whether the edited image shows the requested state or, for a source-relative edit, a perceptible change in the requested direction. \emph{Identity preservation} (ID) checks whether the same person remains recognizable. \emph{Non-target preservation} (P) checks whether unrelated features such as clothing, hairstyle, and scene context remain consistent with the source. The last two scores compare each edited image with its parent.

\paragraph{Acceptance and retries.} In automated generation, InternVL3.5-14B \citep{Wang2025InternVL35} and Qwen3-VL-8B-Instruct \citep{Bai2025Qwen3VL} assessed their assigned criteria. Where specified, numerical geometry checks assessed the direction and magnitude of source-relative changes. Each required rubric score had to reach 3 or 4 on a 0--4 scale. A missing judgment failed the criterion. An edit passed automated verification only if every required check passed. Neural editing procedures allowing retries kept the parent and frozen instruction fixed, varied the seed, and retained the first passing result within three total attempts. Separate audits of native-resolution images covered selected categorical runs. Residual changes to other visible features can still contribute to the predicted responses.

\subsection{Training and held-out testing}

The training bank contains 200 source identities and supplies the images used to fit and tune the property readouts. The held-out test bank contains 150 separate source identities. All presentations and edited conditions derived from an original portrait stay in its bank. For each property and presentation, an identity contributes only when the required condition set is available.

\begin{figure}[p]
\centering
\includegraphics[page=1,width=\linewidth,height=.86\textheight,keepaspectratio]{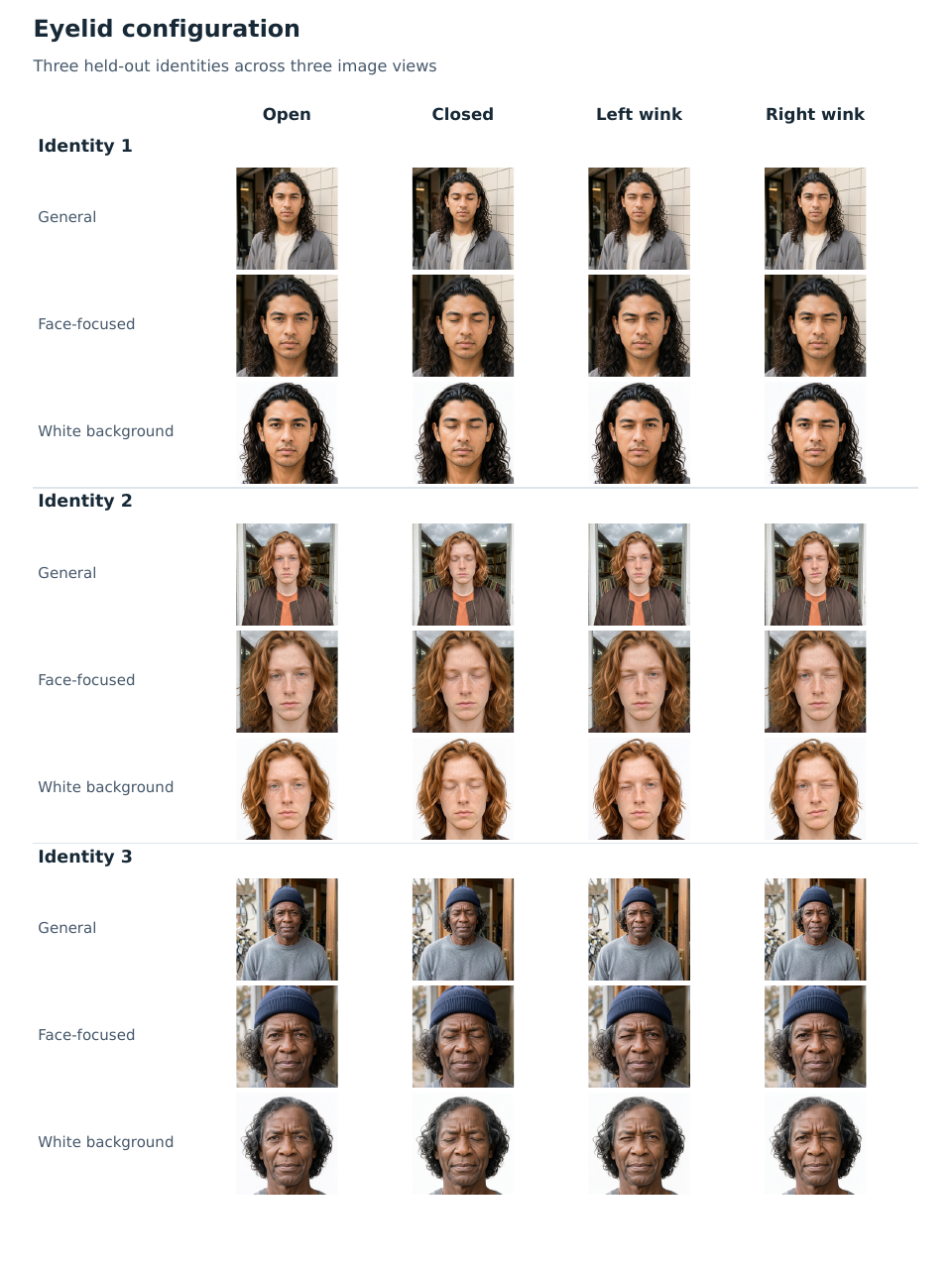}
\caption{\textbf{Controlled edits across held-out identities.} In order, the three pages show eyelid configuration, hair arrangement, and nose width for the same three identities. Each block shows full frames across the general, face-focused contextual, and white-background presentations. Wink labels use the viewer's left and right.}
\label{fig:supp_stimuli}
\end{figure}

Figure~\ref{fig:supp_stimuli} shows eyelid configuration, hair arrangement, and nose width for the same three held-out identities. Within each identity block, the columns show all edit conditions and the rows show the three image presentations. The full frames show both the intended change and the surrounding image context.

\clearpage
\clearpage
\begin{figure}[p]
\centering
\includegraphics[page=2,width=\linewidth,height=.90\textheight,keepaspectratio]{figures/S1_stimulus_gallery.pdf}
\suppcontinued{fig:supp_stimuli}{Hair arrangement across the five conditions.}
\end{figure}
\clearpage
\begin{figure}[p]
\centering
\includegraphics[page=3,width=\linewidth,height=.90\textheight,keepaspectratio]{figures/S1_stimulus_gallery.pdf}
\suppcontinued{fig:supp_stimuli}{Nose width across narrower, original, and wider conditions.}
\end{figure}
\clearpage
\section{fMRI Data and Response Prediction}
\label{sec:framework_methods}

\subsection{Measured fMRI and participants}

We analyzed four Natural Scenes Dataset (NSD) participants (1, 2, 5, and 7) \citep{Allen2022NSD} and five LAION-fMRI participants (\texttt{sub-01}, \texttt{sub-03}, \texttt{sub-05}, \texttt{sub-06}, and \texttt{sub-07}) \citep{Zerbe2026LAIONfMRI}. The measured responses to images viewed by these participants provide the paired image--fMRI data used to fit response-prediction models. We apply the fitted models to the generated images to obtain participant-specific predicted voxel responses.
The cohorts contain distinct participants. The LAION-fMRI shared stimulus set includes images from NSD, and the archived LAION-fMRI normalization included held-out measured fMRI trials as well as trials with NSD images. This shared stimulus history is relevant when interpreting agreement between cohorts (Appendix~\ref{sec:evaluation_validation}).

\subsection{Image-to-fMRI models}

Two systems use the Universal Brain Encoder (UBE) architecture \citep{Beliy2024UBE}, with either DINOv2 \citep{Oquab2023DINOv2} or CLIP \citep{Radford2021CLIP} image features. The third system uses a transformer based on \citet{Adeli2023Transformers}, with region-specific queries over DINOv2 image features. The systems span two image-feature families and two readout architectures. All three predict responses for the same nine participants, yielding 27 participant--model combinations.

\subsection{Regions of interest and response preprocessing}

We evaluate eight visual ROIs using participant-specific masks in the corresponding response space. The regions are OFA, FFA-1, FFA-2, EBA, FBA, OPA, PPA, and VWFA. We standardize predicted voxel responses using the participant- and model-specific mean and standard deviation estimated from 10,000 reference images. Voxels without usable reference variance are excluded. The property decoders use an additional feature scaler fitted with the decoder on the fitting data (Appendix~\ref{sec:representation_metrics}).

\newpage
\section{Measures of Property Representation}
\label{sec:representation_metrics}

The five measures address complementary questions about the predicted responses to matched edits. Within a participant, image-to-fMRI model, image presentation, and ROI, let $y_{sc}\in\mathbb{R}^{V}$ denote the predicted pattern of $V$ voxels for condition $c$ of source identity $s$. We use the same condition labels across identities. All conditions for a given identity and presentation originate from the same parent image. Evaluation and aggregation are described in Appendix~\ref{sec:evaluation_validation}.

\subsection{Response sensitivity}

\textit{How much does the predicted pattern change when the property changes?} For a pair of conditions $a$ and $b$ within a source, we compute the root mean square (RMS) voxel change,
\[
  \operatorname{RMS}_{s}(a,b)=\frac{\lVert y_{sb}-y_{sa}\rVert_2}{\sqrt{V}}.
\]
For a property with multiple conditions, we compute this magnitude for each unordered condition pair and average across pairs and eligible test identities. The score is expressed in reference-standardized response units. In a predefined binary contrast, a group can contain several conditions. We average the patterns within each group before computing the between-group change.

\subsection{Coding-direction consistency}

\textit{Does the same edit move the predicted voxel pattern in a similar direction across faces?} For each source, we form a signed change vector $\Delta_s=y_{sb}-y_{sa}$ and normalize it to $u_s=\Delta_s/\lVert\Delta_s\rVert_2$. Coding-direction consistency is the mean cosine similarity $u_s^\top u_t$ across all distinct eligible source pairs $s<t$. The score requires at least two sources with nonzero changes. Larger values indicate that the edit changes the voxel pattern in more similar directions across sources.
For ordered properties, the contrast runs from the lowest to the highest condition. For example, nose width uses the wider minus narrower response within each source. Predefined binary contrasts use a common ordering across sources, such as both eyes open to both gently closed. When a binary contrast groups several conditions, the signed vector is formed from the group-mean patterns.

\subsection{Cross-identity representational geometry}

\textit{Do the relationships among conditions recur across faces?} For each identity we arrange the condition patterns in a $K\times V$ matrix, where $K$ is the number of conditions. We double-center the matrix by removing each condition's mean across voxels and each voxel's mean across conditions. We form a representational dissimilarity matrix (RDM) using $1-r$ between condition patterns, where $r$ is their Pearson correlation \citep{Kriegeskorte2008RSA}. Let $d_s$ contain the upper-triangular distances in a common condition order. Raw cross-identity representational similarity analysis (RSA) averages Pearson correlations between the distance vectors of distinct identities,
\[
  G=\frac{2}{N(N-1)}\sum_{s<t}\operatorname{corr}(d_s,d_t),
\]
where $N$ is the number of eligible identities with defined RDM correlations. For example, eyelid RSA tests whether the distances among open eyes, closed eyes, left wink, and right wink follow a similar pattern across faces.

\paragraph{Fixed-condition adjustment.} One distinctive condition can contribute strongly to the raw geometry. To estimate how much agreement can persist when only that label is preserved, we center and unit-normalize each $d_s$, then average its reordered vectors over all permutations that keep the candidate label fixed. For each candidate label, the reference is the mean dot product of those averaged vectors across distinct identities. We subtract the largest fixed-condition reference from $G$. Adjusted RSA therefore measures the excess geometry agreement above the strongest of these single-label references. The permutation tests for this statistic are described in Appendix~\ref{sec:rsa_inference}.

\subsection{Linear decoding}

\textit{Can a linear readout recover the property condition for a held-out face?} For each task and ROI, we fit $\ell_2$-regularized one-versus-rest logistic classifiers on predicted voxel patterns. The classifier bank supplies a decision score for each condition, and the decoder predicts the condition with the largest score. We standardize features using the fitting data and weight fitting observations by inverse class frequency with normalization within source. When pooling data for fitting, we compute these weights separately in each presentation and give the presentations equal total weight. We score each test presentation separately. Source-relative size and width decoding uses the two edited extremes as classes. Ordinal mouth-openness decoding uses the declared ordered levels as distinct classes.

We report test balanced accuracy, the mean of the class-wise recalls. The nominal chance level is $1/K$ for the $K$ decoded classes. The atlas reports the difference from nominal chance in percentage points, using the retained class count for omission scores. The metric-correlation panels use raw balanced accuracy. Appendix~\ref{sec:readout_evaluation} describes regularization selection and held-out testing.

\subsection{Property-wise encoding}

\textit{How well do condition labels predict the pattern of change within a held-out face?} For each property and ROI, we use one-hot condition indicators to predict voxel patterns with weighted ridge regression. We subtract each source's mean across its conditions from both the response patterns and the condition-indicator vectors. We fit the centered design without an intercept and weight each source equally in the fit. The model estimates condition-related deviations from the source mean.

For each test source, let $Y_s^{\circ}$ be the centered response matrix from the image-to-fMRI model and $\widehat{Y}_s^{\circ}$ the reconstruction from the property readout. We compute
\[
  R_s^2=1-\frac{\lVert Y_s^{\circ}-\widehat{Y}_s^{\circ}\rVert_F^2}{\lVert Y_s^{\circ}\rVert_F^2}
\]
and average across eligible test sources. The denominator is the squared error of a zero-change prediction in the centered space. Sources with a zero denominator have undefined $R^2$. We retain negative values, which indicate greater error than the zero-change baseline.

\newpage
\section{Evaluation and Validation}
\label{sec:evaluation_validation}

\subsection{Held-out identities and readout validation}
\label{sec:readout_evaluation}

The training bank contains 200 source identities, including the identities reserved for validation of the property readouts. The test bank contains 150 separate source identities. All presentations and conditions derived from an original portrait inherit its bank assignment (Appendix~\ref{sec:stimulus_generation}). For each property and presentation, test scores use the eligible identities with the required condition set and defined scores. The image-to-fMRI models are fitted to the measured data described in Appendix~\ref{sec:framework_methods}. The source split governs evaluation on generated stimuli.

For decoding, we select $C\in\{0.1,0.5,1,5,10\}$ by validation balanced accuracy. For pooled-presentation decoders, we average validation balanced accuracy equally across the three presentations. For property-wise encoding, we select the ridge penalty \\ $\alpha\in\{0.1,1,10,100,1000\}$ by mean validation centered $R^2$. Ties favor stronger regularization. We refit each selected readout using the combined fitting and validation identities in the training bank and score it on the held-out test identities. Response sensitivity, coding-direction consistency, and cross-identity geometry are computed directly on eligible test identities.

\subsection{Score aggregation}

We compute each property score within a participant, image-to-fMRI model, image presentation, and ROI. For the reported ROI summaries and cortical maps, we average over presentations and models, then over participants within each cohort. We give the NSD and LAION-fMRI cohort means equal weight.

\subsection{Inference for adjusted RSA}
\label{sec:rsa_inference}

We use 19,999 one-sided permutation draws per candidate fixed label. A draw shuffles the remaining labels independently across source identities, using the same shuffle for a given identity across its presentations, participants, models, and ROIs. We recompute adjusted RSA for each draw and take the largest conditional $p$ value across the candidate fixed labels. To test recurrence in at least two of the three models, we use the Bonferroni partial-conjunction $p$ value $\min(1,2p_{(2)})$, where $p_{(2)}$ is the second-smallest model-specific $p$ value \citep{BenjaminiHeller2008PartialConjunction}. We control the false discovery rate at 5\% using Benjamini--Yekutieli separately for the combined adjusted-RSA tests and the recurrence tests \citep{BenjaminiYekutieli2001FDR}. Each family contains 56 tests (seven properties across eight ROIs).

\subsection{Paired ROI comparisons and uncertainty}

For each property and setting, both ROIs are scored on the same eligible test identities before taking the difference. We use 9,999 bootstrap draws of source identities with replacement, sharing each draw across the two ROIs and all settings. Approximate simultaneous 95\% intervals use the 95th percentile of the family-wide maximum absolute standardized bootstrap deviation. The families comprise 21 adjusted-RSA contrasts, 15 coding-direction contrasts, and 15 RMS contrasts across the three pairs among OFA, FFA-1, and FFA-2. The intervals quantify source-identity variability conditional on the participants, fitted models, and presentations. In Fig.~\ref{fig:main_maps}b, participant points average over models and presentations. Encoder points average over presentations and participants within each cohort, then weight the two cohort means equally. Figure~\ref{fig:supp_pairs} shows the full set of paired contrasts.

\subsection{Direct agreement across fMRI cohorts}

For each matched model family, we compare source-specific RDMs directly between the four NSD participants and the five LAION-fMRI participants, giving 20 fixed cross-cohort participant pairs. We compare RDMs for the same edited source and, separately, for different sources. The two comparisons use the same 18 five-condition property-by-presentation cells, with the median cell correlation as the summary for each ROI and model family (Fig.~\ref{fig:supp_cross_cohort}). This comparison describes how predicted response geometry agrees across cohorts with the shared stimulus history described in Appendix~\ref{sec:framework_methods}.

\subsection{Metric correlations across ROIs}
\label{sec:metric_agreement_methods}

For each participant and ROI, we average each property score over the three presentations and three models, then compute Pearson correlations across properties. The unordered set comprises eye color, gaze direction, mouth expression, hair arrangement, eyelid configuration, hair color, and eyeglasses type. Each displayed coefficient is the median of the nine participant-specific correlations. Figure~\ref{fig:metric_correlations_face}b shows the categorical results for OFA and FFA-1. Figure~\ref{fig:supp_metric_atlas} shows the categorical results for all eight ROIs and a separate analysis of four source-relative properties (ear size, eye size, nose size, and nose width). The categorical correlations use adjusted RSA and the scores defined in the next subsection. The source-relative correlations use RMS, full-span coding-direction consistency, endpoint decoding, and centered encoding $R^2$. All metric-correlation panels share a scale from $-1$ to $+1$.

\subsection{Categorical scores under condition omission}

For categorical RMS, decoding, and encoding in the reported analyses, we account for the influence of individual conditions by dropping each condition in turn. We use the same test identities for the full set and each omission. These identities have complete condition sets, defined RDMs, and nonzero within-source response variance after each omission. For RMS we average the remaining condition pairs. For decoding we exclude the omitted condition's test trials and decision-score column, then score the fitted decoder's choices among the remaining labels. For encoding we center and refit the readout on the retained conditions and evaluate it on those conditions in the test bank. For each metric we retain the lowest score across omissions. The omitted condition associated with that minimum can differ by metric. The categorical correlation matrices pair these three scores with adjusted RSA computed on the full condition set.

\subsection{Cortical map visualization}

Figure~\ref{fig:metric_correlations_face}a illustrates the four eyelid conditions using crops from two held-out identities in the white-studio presentation. Wink labels use the viewer's left and right. Responses are predicted from the full images and the maps summarize eligible identities across the three presentations, three models, and nine participants using the group-level aggregation above.

To display each bilateral ROI score, we use an \texttt{fsaverage} flat-surface reference. We average functional-localizer masks from the four NSD participants and compute ROI occupancy within each mesh triangle. We assign each displayed triangle to its highest-occupancy ROI when that occupancy is at least $0.20$. Both hemispheres use the same spatial scale. The adjusted RSA and encoding maps each use their own numerical color scale.

\clearpage
\section{Supplementary Figures and Results}
\label{sec:supplementary_results}

\subsection{Complete regional atlas}

\begin{figure}[!htbp]
\centering
\includegraphics[page=1,width=\linewidth,height=.76\textheight,keepaspectratio]{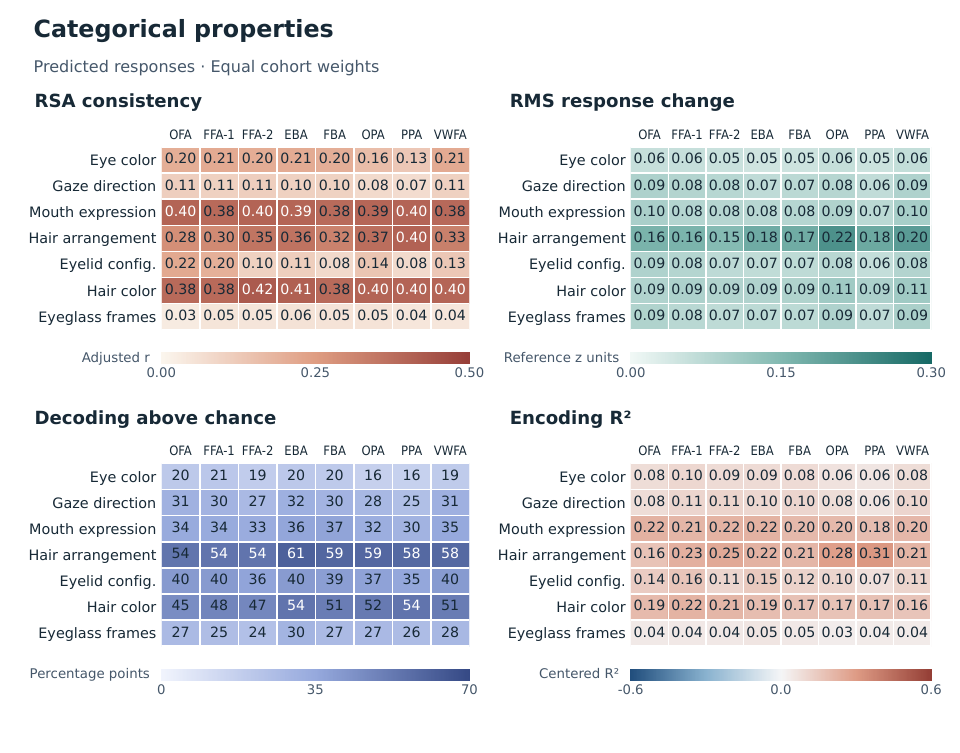}
\caption{\textbf{Complete property-by-ROI atlas.} Three pages cover seven categorical properties, five ordered properties, and four predefined binary contrasts across eight ROIs. Categorical panels show adjusted RSA, RMS sensitivity, decoding above nominal chance, and centered encoding $R^2$. Ordered panels use direction consistency in place of RSA. Binary contrasts show direction consistency and RMS.}
\label{fig:supp_atlas}
\end{figure}

Figure~\ref{fig:supp_atlas} extends the regional profiles in Fig.~\ref{fig:main_maps}a to the full set of categorical, ordered, and binary analyses. The numerical scales are shared across panels for each metric. Across the categorical atlas, all 56 property--ROI combinations exceeded the fixed-condition reference and 54 showed recurrence in at least two encoders (5\% FDR per test family, Appendix~\ref{sec:rsa_inference}).

\clearpage
\begin{figure}[p]
\centering
\includegraphics[page=2,width=\linewidth,height=.84\textheight,keepaspectratio]{figures/S2_complete_roi_atlas.pdf}
\suppcontinued{fig:supp_atlas}{Ordered property results.}
\end{figure}
\clearpage
\begin{figure}[!htbp]
\centering
\includegraphics[page=3,width=\linewidth,height=.72\textheight,keepaspectratio]{figures/S2_complete_roi_atlas.pdf}
\suppcontinued{fig:supp_atlas}{Predefined binary contrasts.}
\end{figure}
\clearpage

\subsection{Paired face-region comparisons}

In the OFA--FFA-2 comparison, eyelid configuration favors OFA ($\Delta r=.113$, simultaneous 95\% interval $[.058,.168]$), and hair arrangement favors FFA-2 ($\Delta r=-.071$, $[-.101,-.040]$). All nine participant averages favor the respective regions for these two properties. The eye-color difference is close to zero ($\Delta r=-.002$, $[-.031,.027]$).

\par\medskip\noindent\begin{minipage}{\linewidth}
\centering
\includegraphics[page=1,width=\linewidth,height=.71\textheight,keepaspectratio]{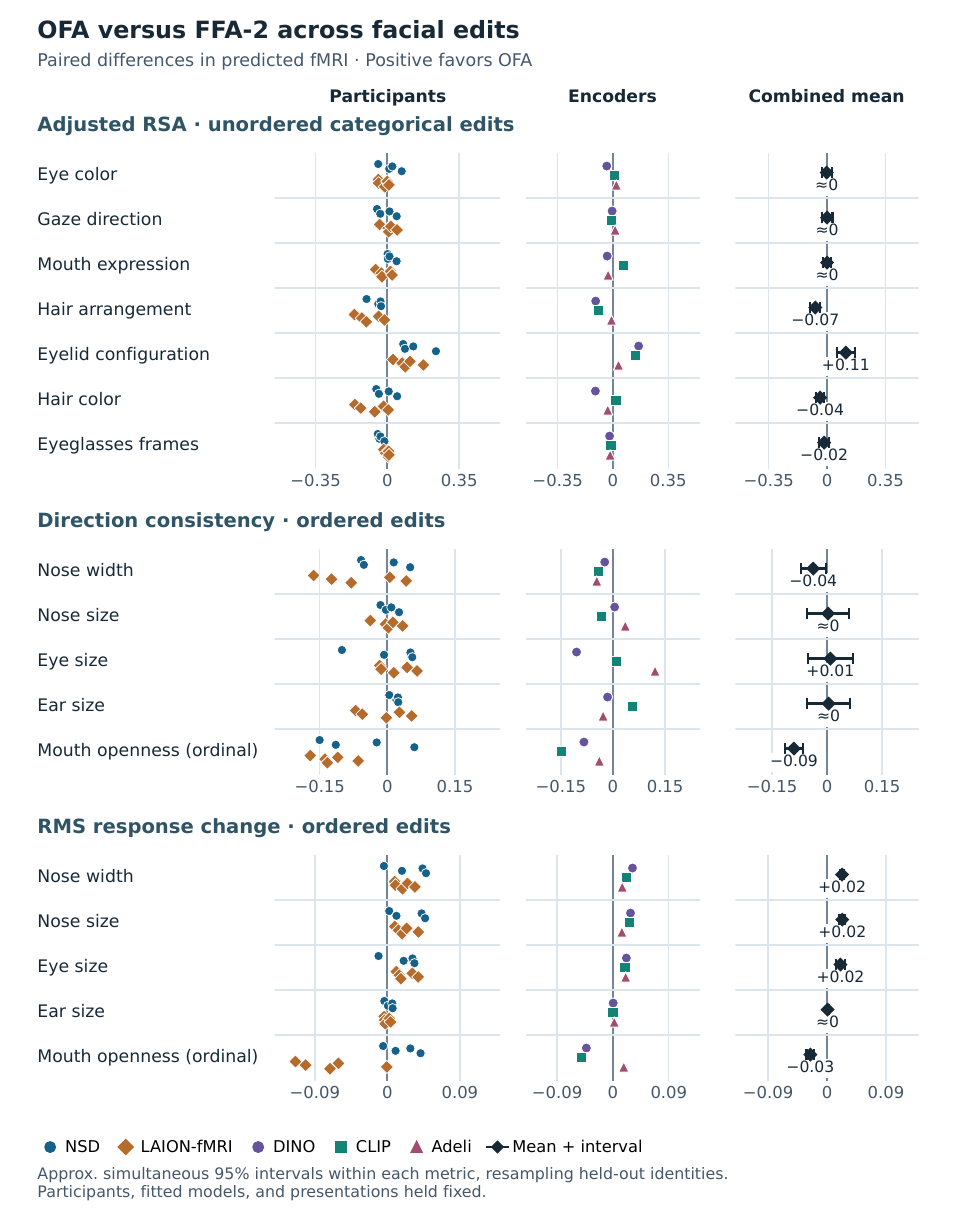}
\appendixfigurecaption{\textbf{All paired face-ROI comparisons.} The three pages show 51 contrasts among OFA, FFA-1, and FFA-2. Each pair has adjusted RSA for seven categorical properties and direction consistency and RMS sensitivity for five ordered properties. Positive values favor the first region named in each plot. Bars show approximate simultaneous 95\% source-identity bootstrap intervals within each metric family.}
\label{fig:supp_pairs}
\end{minipage}\par
\clearpage
\begin{figure}[p]
\centering
\includegraphics[page=2,width=\linewidth,height=.91\textheight,keepaspectratio]{figures/S3_paired_face_roi_comparisons.pdf}
\suppcontinued{fig:supp_pairs}{Paired face-region comparisons.}
\end{figure}
\clearpage
\begin{figure}[p]
\centering
\includegraphics[page=3,width=\linewidth,height=.91\textheight,keepaspectratio]{figures/S3_paired_face_roi_comparisons.pdf}
\suppcontinued{fig:supp_pairs}{Paired face-region comparisons.}
\end{figure}
\clearpage

\subsection{Direct cross-cohort representational geometry}

Same-identity RDM agreement is higher in all 24 ROI--encoder combinations. Different-identity comparisons also yield positive median RDM correlations, ranging from $.33$ to $.51$ across ROI--encoder combinations.

\par\medskip\noindent\begin{minipage}{\linewidth}
\centering
\includegraphics[page=1,width=\linewidth,height=.73\textheight,keepaspectratio]{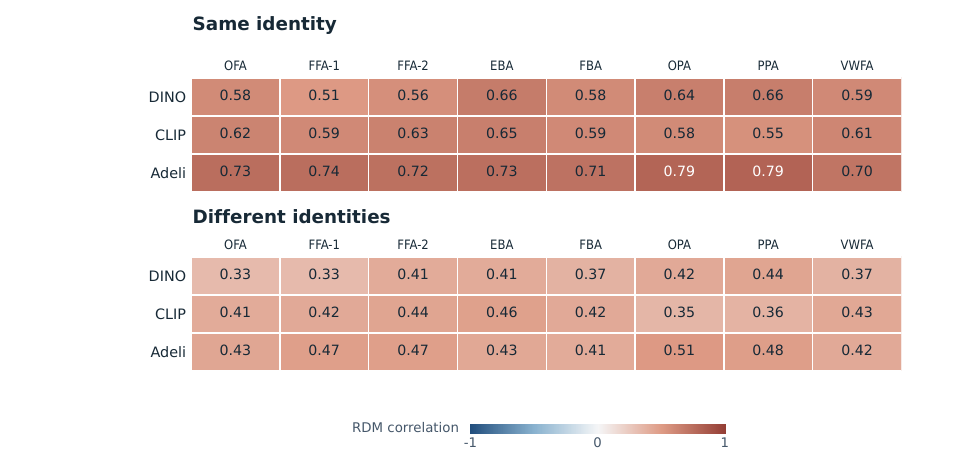}
\appendixfigurecaption{\textbf{Cross-cohort representational geometry.} The top panel compares the same edited identities across NSD and LAION-fMRI. The bottom compares different identities. For each ROI and matched model family, both panels summarize 20 fixed cross-cohort participant pairs. Each cell shows the median RDM correlation across the same 18 combinations of six five-condition categorical properties and three image presentations.}
\label{fig:supp_cross_cohort}
\end{minipage}\par

\clearpage
\subsection{Metric correlations across visual regions}

\par\medskip\noindent\begin{minipage}{\linewidth}
\centering
\includegraphics[page=1,width=\linewidth,height=.78\textheight,keepaspectratio]{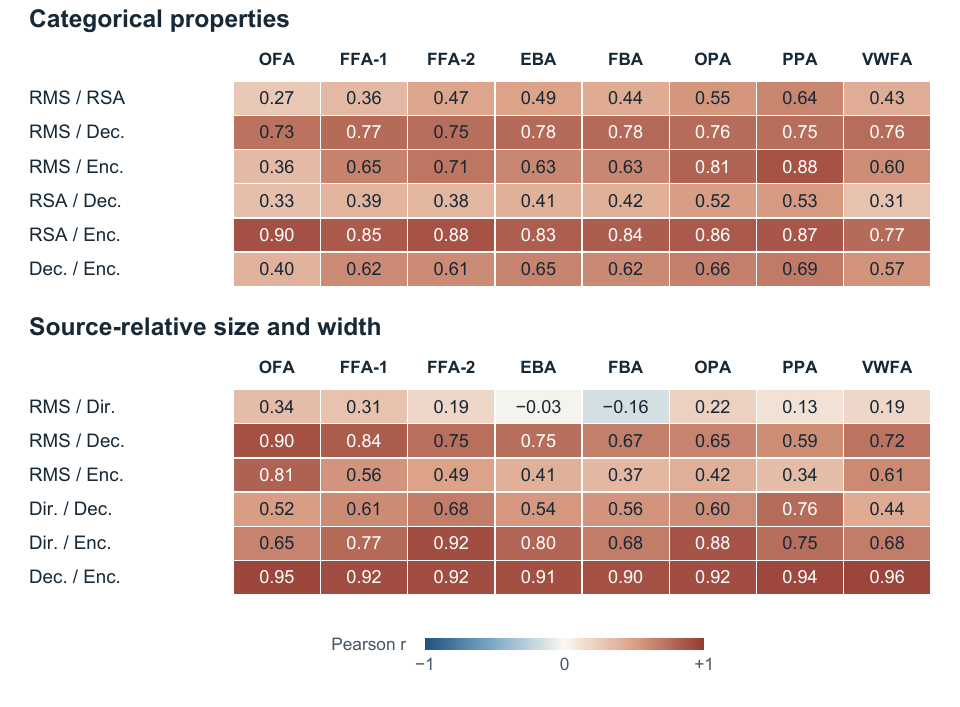}
\appendixfigurecaption{\textbf{Metric correlations across eight ROIs.} Each cell is the median of nine within-participant Pearson correlations across seven categorical properties (top) or four source-relative size and width properties (bottom). Property scores are averaged across three image presentations and three image-to-fMRI models within each participant before calculating the correlations. The categorical panel uses adjusted RSA and the condition-omission summaries for RMS, decoding, and encoding used in Fig.~\ref{fig:metric_correlations_face}b. The source-relative panel uses full-span coding-direction consistency (Dir.) and endpoint decoding. Decoding (Dec.) is raw balanced accuracy, and encoding (Enc.) is centered $R^2$.}
\label{fig:supp_metric_atlas}
\end{minipage}\par

\end{document}